# Controlled nucleation and growth of buried ferroelectric domains using silicon-compatible technology

Joachim Montoussé[1,2], Micka Bah[1,*], Kevin Alhada-Lahbabi[3], Kevin Nadaud[1], Silvana Mercone[1], Alexis Drouin[2], Brice Gautier[3], Didier Landru[2], Guillaume F. Nataf[1,**]

[1] GREMAN UMR 7347, Université de Tours, CNRS, INSA-CVL, 16 rue Pierre et Marie Curie, 37071 Tours, France

[2] Innovation, SOITEC, Parc Technologique des Fontaines, Chemin des Franques, 38190 Bernin, France

[3] INSA Lyon, CNRS, Ecole Centrale de Lyon, Université Claude Bernard Lyon 1, CPE Lyon, INL, UMR5270, 69621 Villeurbanne, France

* micka.bah@univ-tours.fr
** guillaume.nataf@univ-tours.fr

## Abstract

Ferroelectrics have become essential for next-generation energy-efficient oxide electronics. Their functionality is intricately linked to their ferroelectric domain structure, highlighting the critical role of domain engineering. However, with current techniques, domains must nucleate first at the surface before propagating towards the inside of the ferroelectric, limiting accessible device designs and hence performances. Here, we achieve the nucleation and growth of buried ferroelectric domains in lithium tantalate, a prototypical ferroelectric material widely used in industry. We combine light ion hydrogen implantation and annealing to create an artificial interface deep within the ferroelectric, which acts as nucleation plane, and thus achieve precise control over the depth and thickness of subsurface ferroelectric domains. Using secondary ion mass spectrometry, piezoresponse force microscopy and phase field simulations, we unravel the central role of ion migration in the process. Our results indicate that the formation of buried ferroelectric domains with opposite ferroelectric polarization could be driven by an induced electric field arising from fixed lithium vacancies, initially suppressed by hydrogen ions. Our strategy, using processes compatible with CMOS technology, paves the way for three-dimensional engineering of ferroelectric domains, enabling advanced electronic and acoustic functionalities, such as high-frequency acoustic filters.

**Keywords:** ferroelectric, implantation, domains, domain walls, switching, interface

# 1. Introduction

Ferroelectrics are multifunctional materials that exhibit a spontaneous electric polarization. Ferroelectric domains are regions with uniform polarization orientation that can be nucleated, manipulated, and erased. These domains directly determine device functionality in a wide range of applications, including actuators, sensors, filters, capacitors, and memory devices[1,2]. This renders the precise control over domain formation critical for the integration of ferroelectric oxides into advanced nanoscale devices.

Current techniques developed to manipulate ferroelectric domains involve either the application of an electric-field or a mechanical stress[3–5]. They have demonstrated their relevancy for applications in which fast dynamic and energy efficiency is desired. However, in both cases, domains first nucleate at the surface and then propagate inward through the sample. This domain formation mode imposes severe limitations on the performance of devices, which could be overcome with control over buried ferroelectric domains, in particular when only fixed domain architectures are needed. For instance, acoustic filters, currently confined to sub-10 GHz range, could achieve frequencies an order of magnitude higher with the creation of buried domain layers parallel to the device surface[6–8], paving the way for 6G applications. Similarly, next-generation computing based on nanoscale ferroelectric domain walls requires large-scale charged domain walls parallel to the surface[9–12], which conventional techniques cannot produce.

Ion implantation is an appealing approach to create tailored ferroelectric domain structures, given its extensive use in the semiconductor industry. This well-established clean-room technique has been successfully applied to transfer thin ferroelectric layer via the Smart Cut™ process[13]. Although overlooked in ferroelectrics, ion implantation has already shown promising results by enhancing ferroelectric and piezoelectric properties[14,15], reducing leakage currents[16,17], inducing new phases[18,19], and creating antiphase boundaries[20].

Here, we use hydrogen ion ($H^+$) implantation followed by annealing to create an artificial interface, which acts as nucleation plane, to precisely control the depth and thickness of buried ferroelectric domains, in lithium tantalate ($LiTaO_3$). We demonstrate that this method provides an effective means to create large-scale ferroelectric domains at targeted depths and enables three-dimensional engineering of ferroelectric domain structures.

## 2. Formation of a buried ferroelectric domain

We initiate our study with a congruent 42°RY-oriented bulk single crystal of $LiTaO_3$ (Fig. 1a,b). Hydrogen ion implantation was performed on the full area of the sample at a dose of $6.0 \text{ x } 10^{16}$ at $cm^{-2}$, selected to avoid microcracks and crystal ion slicing[21], which occurs near $7.0 \text{ x } 10^{16}$ at $cm^{-2}$ (ref. [22]), and with an energy chosen to achieve an implantation peak 800 nm below the surface. After implantation, X-ray diffraction reciprocal space maps reveal two peaks at lower $2\theta$ angles than the nominal reflection of the unaltered lattice at 84.22° (the rightmost peak; Fig. 1a,c). These peaks correspond to expansion of the crystal’s *c*-axis. The leftmost peak (83.36°) corresponds to the most strained part of the implanted layer, i.e., the implantation peak. The central peak (83.91°) corresponds to the surface layer, which is strained by the implantation (hence its position to the left of the unstrained $LiTaO_3$ peak below the implanted layer), but to a lesser extent than at the implantation depth. These peaks are accompanied by satellite peaks, which are diffraction fringes induced by lattice parameter expansion in the implanted region[23]. The periodicity of these fringes arises from the Gaussian dispersion of the lattice parameter in this region. By applying the strain model established by Sousbie *et al.* for silicon[24], we calculated local strain values of $\varepsilon_{33} = 3.0 \times 10^{-3}$ at the surface and $\varepsilon_{33} = 8.3 \times 10^{-3}$ at the implantation peak following implantation.

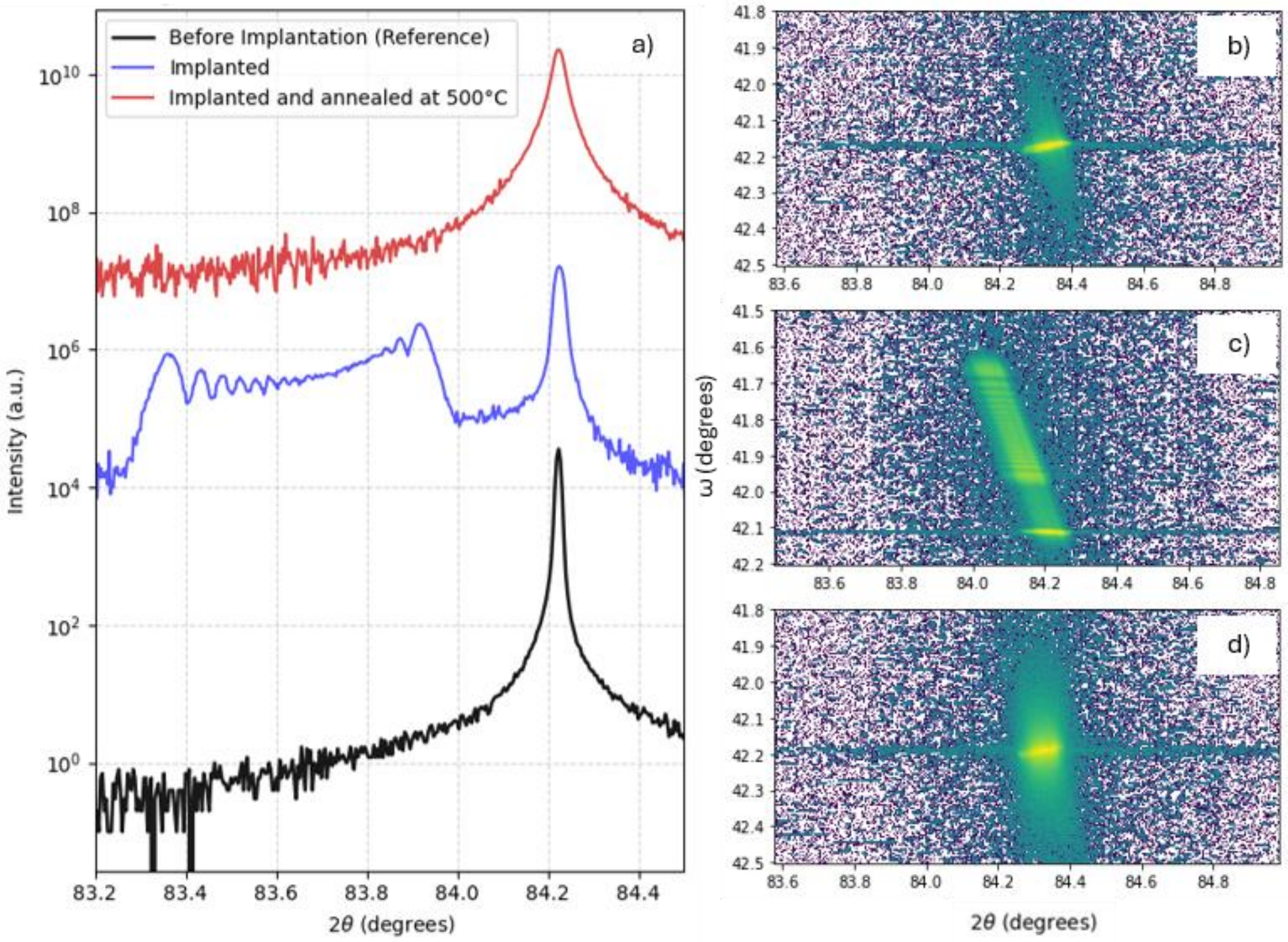

**Figure 1.** (a) Diffractograms and (b,c,d) reciprocal space maps centred on the (0012) reflection of $LiTaO_3$ bulk samples. (b) Pristine, (c) after hydrogen ion implantation, (d) after hydrogen ion implantation followed by annealing at 500°C.

Piezoresponse Force Microscopy (PFM), carried out on a bevelled sample to probe both surface and subsurface regions, and improve the spatial resolution of the measurement (Supplementary S1), confirmed that after implantation the sample remained in a single domain state with the 42°RY-orientation, i.e., a component of the polarization is parallel to the normal outward surface. This indicates that ion implantation did not induce a reversal of the polarization (Figure 2a). The implantation led to a reduction in piezoelectric amplitude just before the implantation peak, where hydrogen and associated vacancies are most concentrated, and lattice parameters change. This decrease in amplitude is interpretated as a reduction of the piezoelectric activity in the absence of obvious electrostatic artefacts.

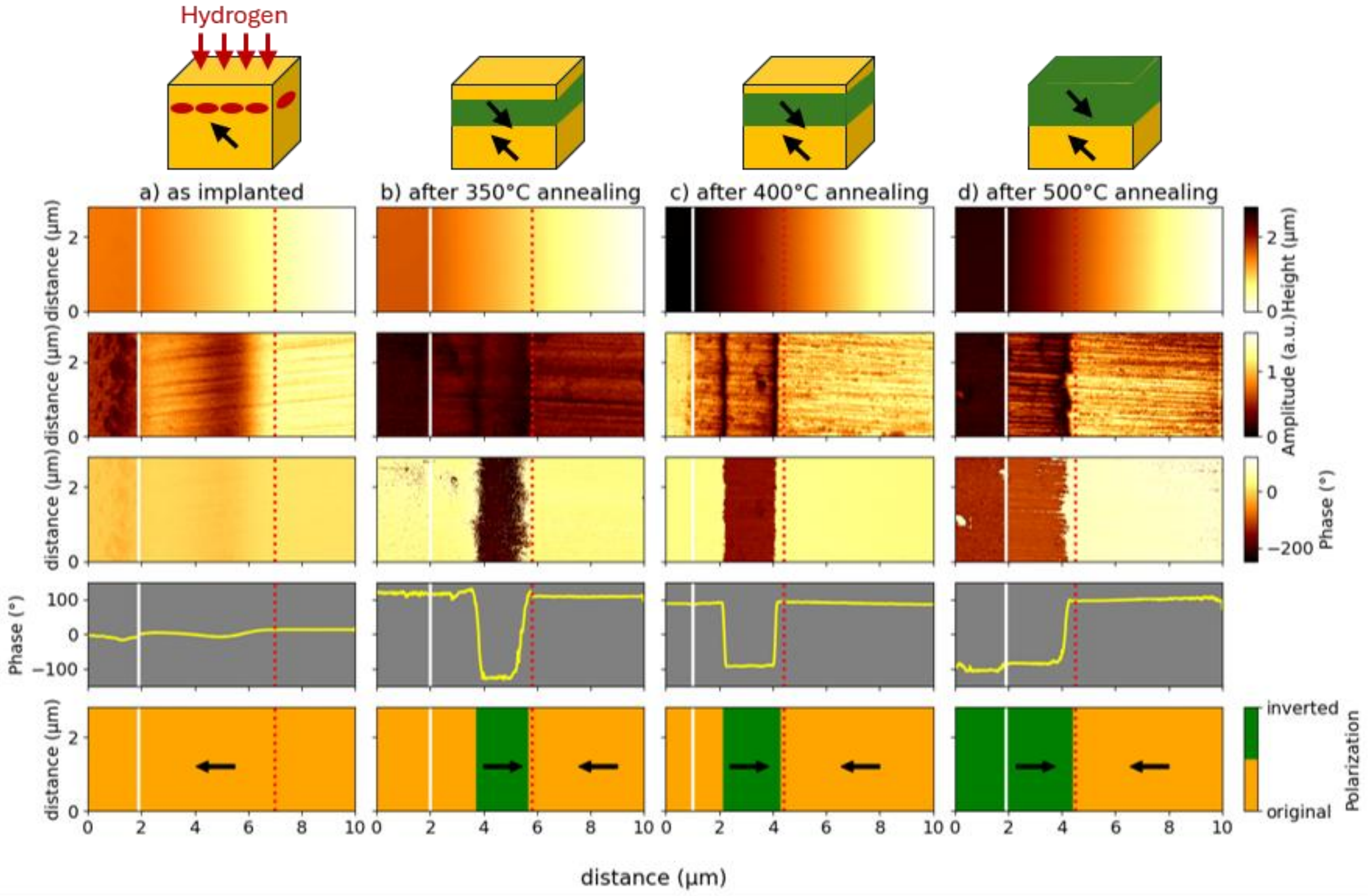

**Figure 2: Formation of a buried ferroelectric domain in $LiTaO_3$.** Topography, PFM amplitude, PFM phase and schematics of the domain structure following (a) hydrogen ion implantation, and hydrogen ion implantation followed by annealing at (b) 350°C, (c) 400°C and (d) 500°C. The white line indicates the surface-bevel transition, and the red dashed line indicates the implantation depth. The *x*-axis has not been corrected by the amplification factor $1/\sin\alpha$ (with $\alpha=10°$) of the beveling. In the bottom schematics, the black arrows indicate the projection of the ferroelectric polarization on the surface.

After annealing at 350°C for 1 h and cooling down to room temperature, PFM phase imaging revealed a distinct contrast in a region extending from the implantation depth to 370 nm beneath the top surface (Figure 2b). It corresponds to a polarization oriented antiparallel to the normal outward surface, confirming the successful formation of a ferroelectric layer with opposite polarization to the original one, buried below the surface. The recovered PFM amplitude along with an opposite PFM phase contrast demonstrate the quantitatively significant piezoelectric properties of the formed domain. Nucleation of this buried domain occurs between 300°C (no inversion observed) and 350°C (inversion). The domain is bound by a head-to-head domain wall at the implantation depth and a tail-to-tail domain wall closer to the surface. This domain structure remains over years (Supplementary S2), demonstrating its excellent stability, even though head-to-head and tail-to-tail domain walls in ferroelectrics are energetically costly and typically unstable[25].

| Parameter | Ion implantation | Electric field poling | Mechanical writing (AFM) | Ref. |
|---|---|---|---|---|
| **Depth control** | Yes (via implantation energy) | No (surface nucleation only) | No (surface nucleation only) | 4 |
| **Electrodes required** | No | Yes | No | 3,4 |
| **Fixed domain Architecture** | Yes | No | Yes (backswitching not possible with tip) | 3 |
| **Wall roughness** | ~12 nm | ~11 nm | ~15 nm | 3,26 |
| **Inversion threshold** | Thermal: 300°C (no electric field) | Electric field: ~1-10 kV $mm^{-1}$ | Mechanical force: ~µN range (tip pressure) | 3,27 |
| **Lateral uniformity** | Micrometers to millimeters (wafer-scale) | Micrometers (limited by electrode pattern) | Nanometers to micrometers (tip scanning) | 3 |
| **Scalability** | Wafer-scale (industrial implanters) | Wafer-scale (electrode lithography) | Lab-scale (serial writing) | 4 |
| **Compatibility** | CMOS-compatible (standard ion implantation) | Requires electrodes (metallization) | No electrodes, but serial process | 3,4 |

**Table 1: Comparison between ion implantation and conventional electric field poling and mechanical writing methods.** Key parameters for $LiTaO_3$ and perovskite ferroelectric oxides.

Upon annealing at a higher temperature (400°C for 1 h), the tail-to-tail domain wall front shifts 180 nm closer to the surface, demonstrating that temperature effectively controls the thickness of the buried ferroelectric layer (Figure 2c). Both domain walls are smooth across the sample, with maximum root-mean-square roughness of 12 nm, comparable to the surface produced when domains are nucleated from the surface with applied electric fields[26] (Table 1, Supplementary S3). This experiment successfully validates that hydrogen ion implantation can create subsurface ferroelectric domains at large scale and controlled depths. Further annealing at 500°C for 1 h allows the formed domain to extend to the surface while remaining confined by the implantation depth on the opposite side (Figure 2d). X-ray reciprocal space maps confirm that the annealed crystal is strain-free and matches the nominal *c*-axis lattice parameter (Fig. 1a).

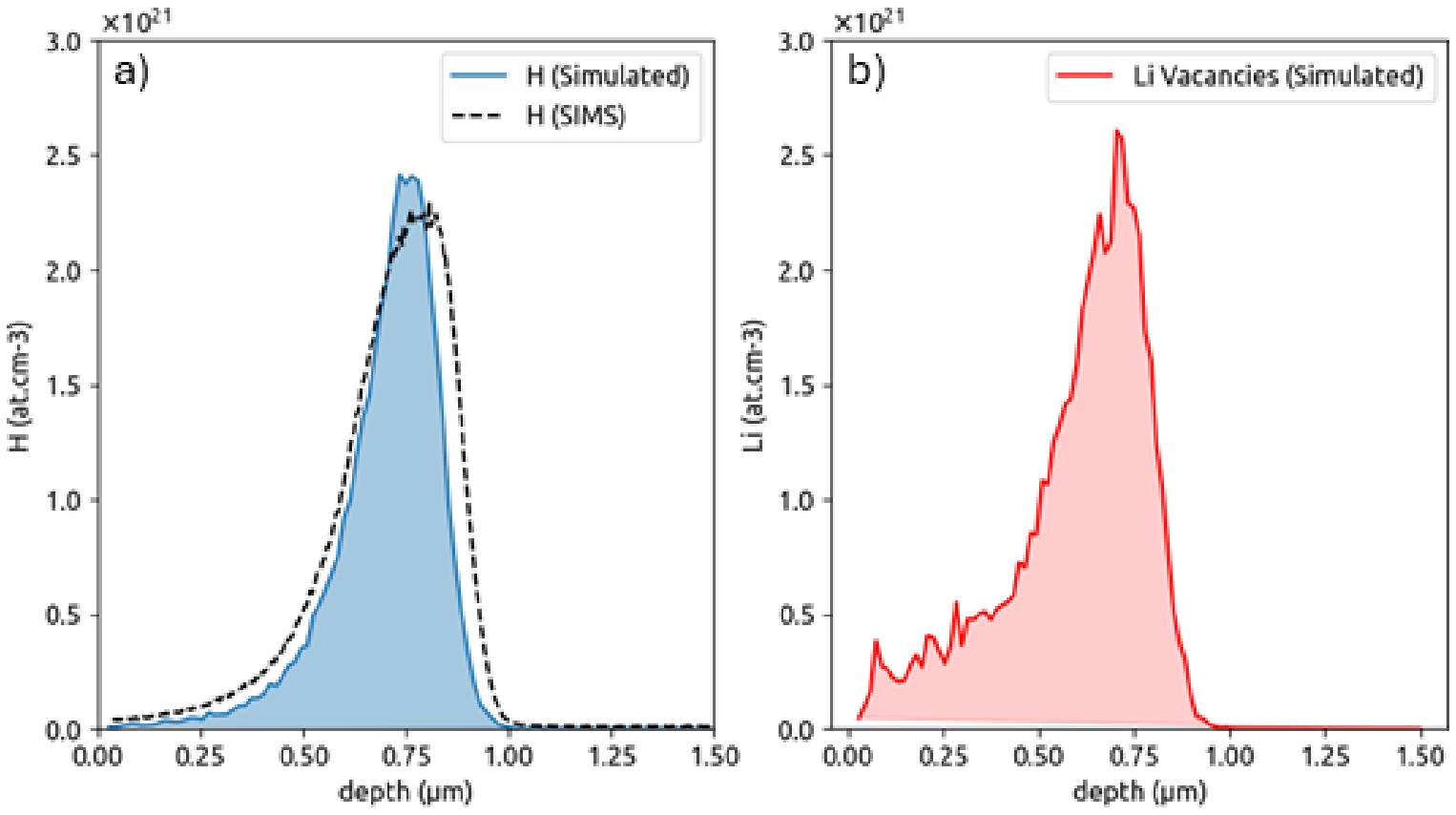

**Figure 3: Hydrogen and lithium vacancy concentrations after implantation.** (a) SRIM simulations and SIMS measurements of hydrogen concentrations after implantation. (b) SRIM simulations of lithium vacancy concentrations after implantation.

## 3. Electric field generated by lithium vacancies

To unravel the mechanism that drives polarization reversal, we studied the chemical composition of the samples after ion implantation and annealing. Dynamic Secondary ion mass spectrometry (D-SIMS) was used to quantify hydrogen content (Figure 3). In the as-implanted sample, an hydrogen peak was observed near the targeted implantation depth, with a concentration close to $2.5 \times 10^{21}$ at $cm^{-3}$, in excellent agreement with Stopping and Range of Ions in Matter (SRIM) simulations (Figure 3a). SRIM simulations also predict the formation of lithium vacancies, but their concentration can’t be assessed by D-SIMS due to matrix effects[28] (Figure 3b).

After annealing, the hydrogen concentration peak was reduced in intensity and broader, indicating that hydrogen diffused towards the surface (Figure 4). Following annealing at 300°C, the hydrogen concentration decreased fourfold. Further annealing above 400°C reduced it to detection limit levels (Figure 4).

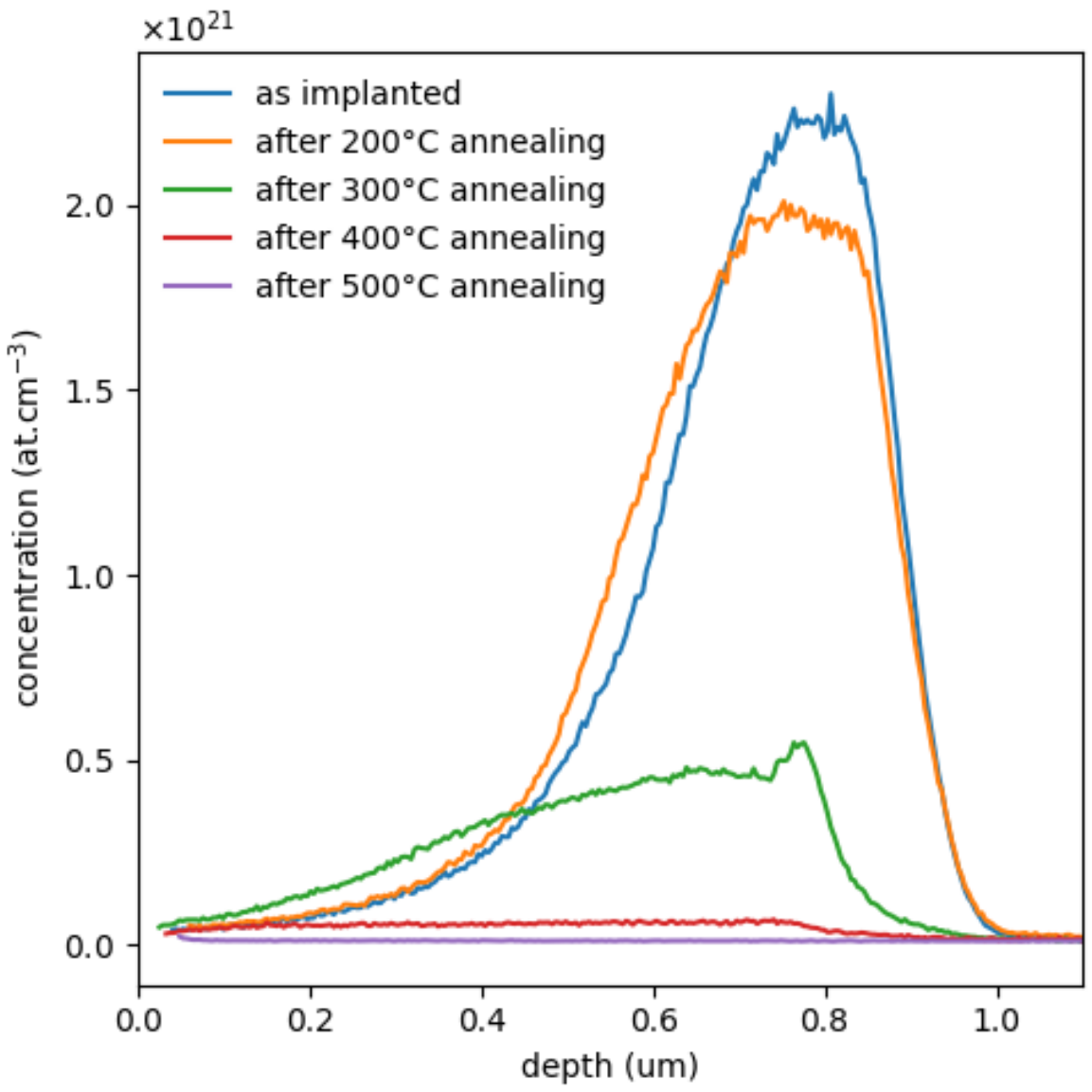

**Figure 4: Hydrogen concentrations after annealing.** Hydrogen concentrations measured by D-SIMS after implantation and different annealing.

To gain a deeper understanding of the influence of hydrogen and lithium vacancies on the domain structure, phase-field simulations were performed. Phase-field modelling has become a widely used computational approach for investigating the switching behaviour of ferroelectric materials[29–31]. Concentrations of lithium vacancies and hydrogen were assumed identical in the sample as implanted (Supplementary S4), since the lithium concentration can’t be experimentally assessed[28]. The concentration of lithium vacancies was considered to remain constant for annealing temperatures below 500°C, while the hydrogen concentration was changed based on temperature-dependent D-SIMS profiles. This is consistent with literature indicating that lithium diffusivity is three orders of magnitude lower than hydrogen diffusivity[32,33]. As hydrogen is positively charged, its gradient generates an internal electric field directed towards the surface. Negatively charged lithium vacancies produce an electric field in the opposite direction. After implantation, these fields balance each other, resulting in a net zero charge and leaving the ferroelectric polarization unchanged (Figure 5a). During annealing, the hydrogen gradient is progressively suppressed and electric fields become unbalanced, as in processes observed in proton-exchange experiments[34,35]. Up to 300°C, the polarization remained the same (Figure 5b). At 400°C, the appearance of a net negative charge leads to the emergence of a buried domain. It nucleated at the implantation peak and extended towards the surface without reaching it (Figure 5c). Further annealing at 500°C promoted additional growth towards the surface, as in experimental observations (Figure 5d).

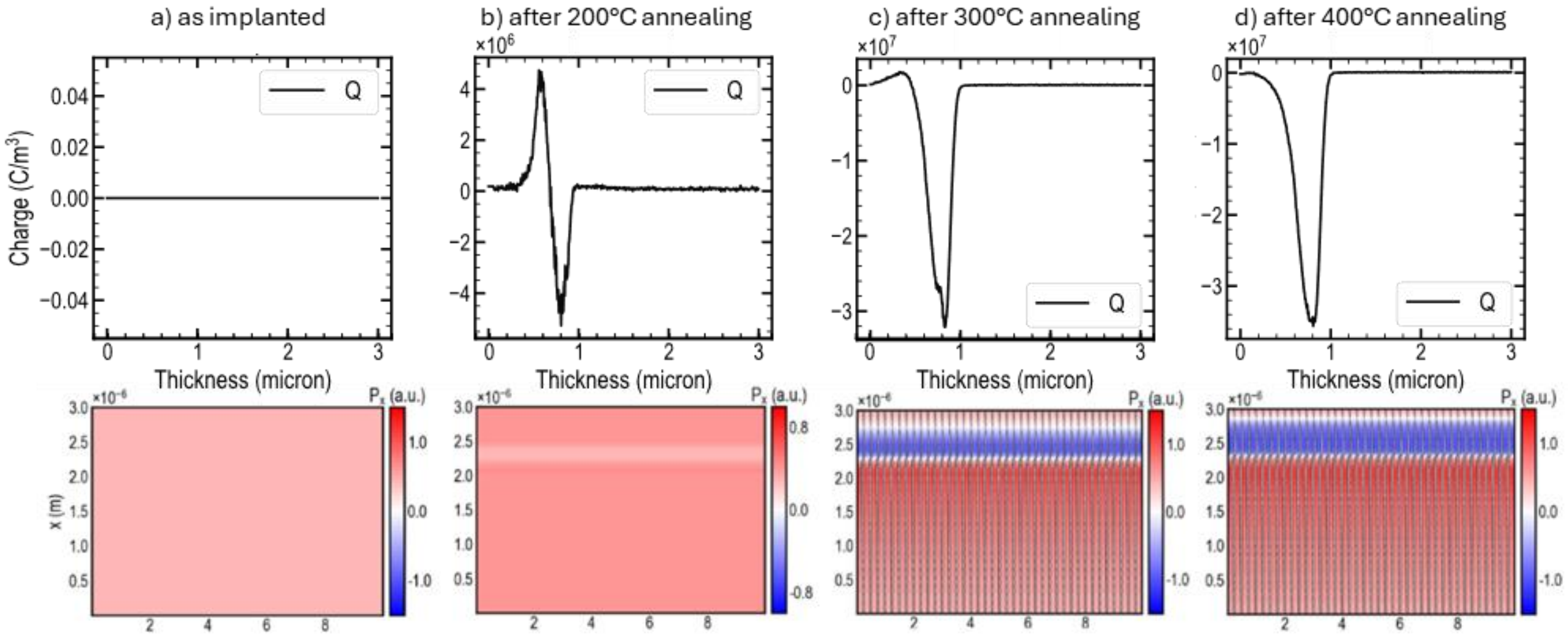

**Figure 5: Phase field simulations of the domain structures.** Charge profiles resulting from hydrogen and lithium vacancies concentrations, and polarization in $LiTaO_3$ following (a) hydrogen ion implantation, and hydrogen ion implantation followed by annealing at (b) 200°C, (c) 300°C and (d) 400°C.

Thus, experimental and phase field modelling data are consistent and suggest that the formation of buried ferroelectric domains could be driven by an induced electric field arising from fixed lithium vacancies. The implantation depth defines the nucleation front. Annealing modulates the hydrogen profile, which initially suppresses the electric field generated by lithium vacancies, and governs the thickness of the ferroelectric domain. Note that an electric field is also generated towards the interface, but this field is aligned with the initial direction of the ferroelectric polarization and thus does not trigger ferroelectric domain growth.

## 4. Conclusion

Unlike current techniques, which initiate domain nucleation at the surface, our method enables the nucleation and growth of ferroelectric domains beneath the surface. Through a detailed analysis of the chemical changes induced by light ion implantation and annealing, we demonstrate that the formation of buried ferroelectric domains could be driven by an internal electric field generated by lithium vacancies created during implantation. This field would be screened by an opposite electric field generated by implanted hydrogen that can be modulated with annealing. Most interestingly, this approach, which benefits from CMOS-compatible techniques, is compatible with commercially available $LiTaO_3$-on-silicon wafers. It successfully controls the depth and thickness of domain formation, allowing the creation of buried ferroelectric domains, and can modify existing domains with precision.

Hydrogen ion implantation for controlling domain structures is not limited to $LiTaO_3$ and can be extended to other ferroelectric materials, particularly uniaxial ferroelectrics such as $LiNbO_3$[27]. Our findings introduce a novel approach for manipulating domains in both bulk and thin-film samples to enable true three-dimensional engineering of ferroelectric domain structures at a wafer scale. This approach opens the possibility of creating superlattices based on alternating ferroelectric domains, rather than alternating materials, to modulate phonon transport and enable the development of novel phononic devices[36,37].

## 5. Methods

**Samples.** 42°RY congruent blackened single-side polished bulk single crystals of $LiTaO_3$ grown by the Czochralski method were used in this study. The 42°RY cut is defined by rotating the crystal’s coordinates relative to its standard axes. Starting from a standard Y-cut crystal plate, it is rotated 42° counterclockwise around the X-axis ([2 -1 0] direction).

**SRIM simulations.** Simulations were performed with detailed calculation and full cascades mode in the SRIM 2013.00 software. The target was a custom-made $LiTaO_3$ crystal described by a density of 7.46 g $cm^{-3}$ in the software’s database.

**Ion implantation.** Hydrogen implantation was performed at room temperature on industrial implanters compatible with 300 mm wafers, with a current of 200 µA and a plasma flood gun to limit surface charging. Sample holders were cooled with water during the process. Implantation energies were selected using SRIM simulations.

**D-SIMS measurements.** Dynamic SIMS experiments were conducted in EAG facilities using a Physical Electronics ADEPT 1010 quadrupole SIMS instrument with a Cs ion beam at 5keV and collecting negative ions.

**Annealing.** Annealing at different temperatures was performed in air in a tube furnace, with heating and cooling rates of 2°C/min.

**X-ray diffraction.** X-ray diffraction characterization was conducted using a Bruker D8 Discover diffractometer equipped with a compact four-bounce Ge monochromator and an EIGER2 R 500K detector. The incident slits were set to a width of 2 mm, and the X-ray source was a compact IµS Bruker source.

**PFM.** Domain structure and orientation was assessed using a Bruker Icon AFM equipped with a Nanoscope V controller. Measurements were carried out at room temperature in air using diamond-coated tips with an apex radius of 100 nm (resonance frequency of 400 kHz, spring constant of 80 N $m^{-1}$). An AC voltage $V_{AC}$ = 10 V was applied to the sample to read the PFM response while the tip was grounded. This applied voltage is well below the coercive field and helps to increase the signal-to-noise ratio. The modulation frequency was set to 25 kHz. Sample preparation involved cleaving followed by beveling, during which the cross-section was polished with an angle $\alpha=10°$ with respect to the sample surface tangential direction, to allow probing both surface and depth of the sample. By incorporating a bevel of angle $\alpha$, the lateral dimension is geometrically amplified by a factor of $1/\sin\alpha$, facilitating higher-resolution spatial characterization. The data shown corresponds to lateral PFM, calibrated such that a negative phase corresponds to the 42°RY-orientation.

## Phase field simulations

In this work, two-dimensional phase-field simulations were performed to analyze the domain stability of $LiTaO_3$ under the presence of charged profiles. The simulations were conducted on a discretized 2D grid with dimensions of 3 μm $\times$ 100 nm and a grid spacing of $\Delta x = \Delta y = 1$ nm. To well describe the experiments, the polarization axis was assigned a fixed rotation angle of $\theta=42^{\circ}$, representing the tilt of its polarization axis relative to the global coordinate system. The transformation from the global coordinate system to its local representation was applied through the rotation matrix:

$$R(\theta) = \begin{bmatrix} cos(\theta) & -sin(\theta) \\ sin(\theta) & cos(\theta) \end{bmatrix} \tag{1}$$

The evolution of the spontaneous polarization $P(r,t)$ was then obtained from the time-dependent Landau Ginzburg equation[29]:

$$\frac{\partial P_i(r,t)}{\partial t} = -L_0 \frac{\delta F}{\delta P_i}(r,t), (i = 1,2) \tag{2}$$

where $L_0$ is a kinetic coefficient and $F$ is the total free energy, which includes the different energetic contributions,

$$F = \int_V (f_{Landau} + f_{grad} + f_{electric}) dV \tag{3}$$

where $f_{Landau}, f_{grad} \wedge f_{electric}$ are the bulk, gradient, and electric free energy density, respectively. The bulk free energy is described by[38]:

$$f_{Landau} = \frac{-\alpha_1}{2} P_1^2 + \frac{\alpha_2}{4} P_1^4 + \frac{\alpha_3}{2} (P_2^2 + P_1^2) \tag{4}$$

where and $\alpha_1$, $\alpha_2$ and $\alpha_3$ are the Landau coefficients of $LiTaO_3$[38]. The expression of remaining energetic contributions can be found in the literature[30,39]. In the simulations, the electrostatic equilibrium was solved at each timestep, where the electric field was derived from the electrostatic potential $V$:

$$\frac{\partial}{\partial x_i} \left( \frac{\epsilon_0 \epsilon_r \partial V(r)}{\partial x_j} \right) = \frac{\partial P_i(r)}{\partial x_i} - \rho(r) \tag{5}$$

in which $\epsilon_0$ is the vacuum dielectric permittivity, $\epsilon_r$ is the relative dielectric permittivity, $\rho$ is the electric charge density, and $\frac{\partial P_i(r)}{\partial x_i}$ denotes the polarization charge density. The electrostatic equilibrium was solved using the fast Fourier transform spectral method[40] with periodic boundary conditions along the in-plane directions and short-circuit boundary conditions along the out-of-plane direction.

To account for the charge distribution resulting from lithium vacancies and hydrogen concentrations, the electric charge density, $\rho$, was fixed to correspond to the experimentally measured concentrations after annealing at the various temperatures under investigation. To examine the stability of the domain structure in the presence of the charge profile distribution before and after annealing, the polarization was initially set to a uniform out-of-plane orientation along the crystallographic axis. The system was then allowed to relax over 2000 timesteps in the presence of the lithium vacancy and hydrogen distributions. The Landau coefficients were chosen as $\alpha_1 = 1.256 \times 10^9 C^{-2}m^2N, \alpha_2 = 5.043 \times 10^9 C^{-2}m^2N$ and $\alpha_3 = 2.22 \times 10^9 C^{-2}m^2N$, in accordance with Ref. [38]. Due to the lack of available data on the gradient energy coefficient for $LiTaO_3$ in the literature, the value of $G_{110}$ was arbitrarily taken as $1.73 \times 10^{-10} C^{-2}m^4N$, with $G_{11}/G_{110} = 0.6, G_{12}/G_{110} = 0, G_{44}/G_{110} = 0.3$ [30]. The time step was taken as $\Delta t = 0.06t_0$ with $t_0 = 1/(\alpha_0 L_0)$.

## ASSOCIATED CONTENT

### Data Availability Statement

The data that supports the findings of this study are available from the corresponding author upon reasonable request.

### Supporting Information

Sample preparation for piezoresponse force microscopy, stability of buried domains and domain wall roughness, phase field simulations.

### Acknowledgements

This work has been performed with the means of the CERTeM (Microelectronics Technological Research and Development Center) of the French region Centre Val de Loire. This work was supported by Soitec and the Association Nationale de la Recherche et de la Technologie (ANRT) through a CIFRE fellowship (grant no. 2023/0106). This work was co-funded by the European Union (ERC, DYNAMHEAT, No. 101077402). Views and opinions expressed are, however, those of the authors only and do not necessarily reflect those of the European Union or the European Research Council. Neither the European Union nor the granting authority can be held responsible for them.

### Author Contributions

GFN, DL, AD, SM, KN, MB, and JM conceived the study. JM performed PFM measurements, under the supervision of MB. KA performed phase field simulations, under the supervision of BG. JM performed X-ray diffraction measurements. GFN and JM wrote the manuscript. All authors contributed to the discussion of the results and the final version of the manuscript.

## Conflict of Interests

The authors declare no conflict of interests.

For Table of Contents Only

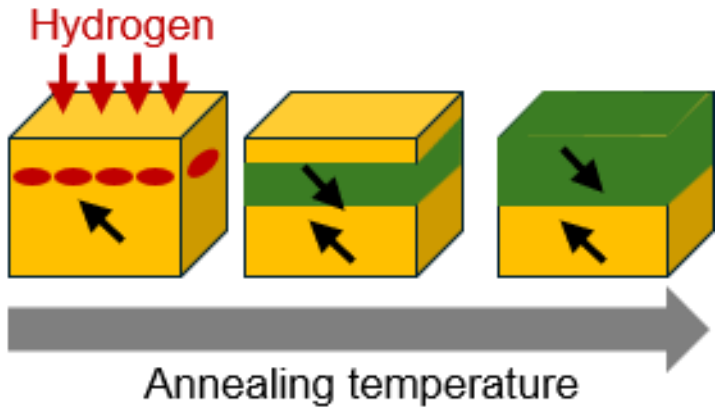